\documentclass{article}

\usepackage{amssymb,amsmath}
\usepackage{fullpage}
\usepackage{graphicx}
\usepackage{appendix}
\usepackage{tikz}
\usepackage{amsmath}	
\usepackage{slashed}
\usepackage[margin=1.0in]{geometry}
\usepackage{setspace}
\usepackage{color}
\usepackage{fancyhdr}
\usepackage{collcell}
\usepackage{datatool}
\usepackage{environ}
\usepackage{latexsym}
\usepackage{amssymb}
\usepackage{epsfig,amsmath,graphics}
\usepackage{epstopdf}
\usepackage{verbatim}
\usepackage{wasysym}
\usepackage{feynmp-auto}
\usepackage{authblk}
\usepackage{xcolor}
\usepackage{enumitem}
\usepackage[utf8]{inputenc}
\usepackage{slashed}
\usepackage{cite}
\usepackage{setspace}
\begin{document}
\title{Micro-Hz Gravitational wave Interferometric Sensor ($\mu$GIS) }

 \date{\today}

\author[1,2]{Reza Ebadi}

\author[1]{Surjeet Rajendran}
\affil[1]{\small Department of Physics \& Astronomy, The Johns Hopkins University, Baltimore, MD  21218, USA}
\affil[2]{\small Department of Physics and Astronomy, University of Delaware, Newark, Delaware 19716, USA}
\maketitle

\begin{abstract}
The $\mu$Hz--mHz gravitational wave band represents a critical observational gap where the primary experimental hurdle is the extreme environmental isolation of test masses over long wave periods, rather than intrinsic sensor shot noise. In this paper, we propose a hybrid atom-optical interferometric satellite architecture to detect gravitational waves in this low-frequency regime. The mission concept utilizes an optical interferometer to measure the distance between two macroscopic test masses that are housed inside two satellites which are separated by a $\sim 10^6$ km baseline. The inertial reference for each test mass is provided by a local ultra-cold atom interferometer.  A central metrological challenge in this setup is the background noise generated by the coupling of the satellite's gravity gradient to the initial position and velocity jitter of the atom cloud. To mitigate this, we develop asymmetric multi-loop atom interferometer sequences---specifically a three-loop $\pi/2 - \pi - \pi - \pi - \pi/2$ sequence---that perfectly cancel this linear coupling while preserving the low-frequency  gravitational wave signal. We demonstrate that these kinematic cancellations are mathematically guaranteed and physically realizable within the compact geometric constraints of a $\sim 10$-meter interferometer operation region, offering a highly viable, single-baseline pathway for space-based low-frequency gravitational wave astronomy using demonstrated and near-term atom-optic technology.
\end{abstract}

\section{Introduction}
\label{sec:intro}
The historic discovery of gravitational waves by the LIGO collaboration above 10 Hz \cite{LIGOScientific:2016aoc} and NANOGRAV's likely discovery around nHz \cite{NANOGrav:2023hvm} has catalyzed efforts to observe such waves across a broad range of frequencies. The LISA experiment \cite{LISA:2017pwj} in the mHz band is on track towards deployment.  The 0.1–10 Hz ``mid-band" between LISA and LIGO has also drawn substantial focus, driving the development of platforms such as DECIGO (optical interferometry)\cite{Kawamura:2023flo}, lunar seismometry \cite{Tissino:2026skt}, and MAGIS (atom interferometry) \cite{Hogan:2015xla, Dimopoulos:2008sv}. More recently, the nHz–mHz gap between NANOGRAV and LISA has emerged as a new frontier. Because expected gravitational wave signals in this low-frequency regime exhibit considerably larger characteristic strains than those at higher frequencies, the primary experimental hurdle is no longer the intrinsic shot-noise limit of modern sensors. Instead, the central challenge lies in achieving extreme environmental isolation for the test masses over the long period of the wave. The need to combat this challenge has motivated proposals that have considered astrometry of white dwarfs \cite{Fedderke:2022kxq} and the the use of km-scale stony asteroids \cite{Fedderke:2021kuy} as test masses. 

Optical interferometry with LISA-style test masses was also proposed for $\mu$Hz frequencies by the $\mu$Ares collaboration \cite{Sesana:2019vho}. This work investigated gravitational wave detection by measuring the distance between three test masses that were separated by $\sim 1$ AU baselines. To detect expected gravitational wave signals, this work showed that the test masses had to be $\sim$ 100 times more stable at $\mu$Hz frequencies than the stability levels that have been demonstrated by the LISA Pathfinder mission. This baseline is a factor of $\sim$ 50 longer than the $\sim$ 2.5 million km LISA baseline. The stability requirements would linearly increase if the baseline had to be shortened for engineering reasons. Indeed, a variety of engineering challenges associated with precision interferometry in formation flying lead the LISA experiment to shrink its baseline from the initially proposed 5 million km down to 2.5 million km. In the absence of well developed experimental methods to probe this band, there is considerable motivation to investigate alternative platforms. 

One such platform was recently identified in \cite{Ebadi:2026cyw}. This work was dominantly concerned with the measurement of the gravito-magnetic accelerations of gravitational waves as a way to distinguish a gravitational wave  from gravity gradient noise that exists \cite{Fedderke:2020yfy} for proof masses in the inner solar system due to the asteroid belt. This noise is relevant for detection at frequencies comparable to the period of the asteroids, and is irrelevant at $\mu$Hz and higher frequencies. While gravito-magnetism permits the separation of the gravitational wave signal from gravity gradient noise, it still requires an ideal proof mass that is only coupled to gravity. Utilizing the ideas of \cite{Hogan:2015xla, Dimopoulos:2008sv}, \cite{Ebadi:2026cyw} suggested a hybrid atom interferometer concept. In this concept, the gravitational wave is detected by measuring the distance between two macroscopic test masses. Each test mass is housed inside a satellite, with the distance between the satellites being $\sim$ million km. The detection concept is thus similar to LISA. However, instead of using the drag free technology of the LISA Pathfinder mission to stabilize the test mass, the inertial motion of the test mass is guaranteed by comparing the acceleration of the test mass against a local atom interferometer. The atoms thus serve as the actual inertial reference necessary for gravitational wave detection. While \cite{Ebadi:2026cyw} identified this as a promising direction for low frequency gravitational wave detection, it did not fully develop the concept by studying the main backgrounds introduced by the use of ultra-cold atoms as inertial references and propose strategies to mitigate these noise sources. 

This detailed study is the focus of the present paper. Unlike \cite{Ebadi:2026cyw} that was primarily interested in the 10 nHz - 100 nHz band, where the need to suppress gravity gradient noise necessitated the use of the suppressed gravitomagntic effect, this paper focuses on gravitational wave detection in the $\mu$Hz - mHz band. In this band, it is sufficient to detect the standard gravito-electric component of the gravitational wave, considerably relaxing the metrological demands on the atom interferometer. The paper is organized as follows: Section~\ref{sec:concept}  details the core experimental concept and specifies the geometric requirements necessary to realize the concept. We discuss achievable sensitivities in section \ref{sec:sensitivities} with atom technology that has been demonstrated on the ground. Section \ref{sec:backgrounds} studies the main sources of noise in this experiment and identifies methods to suppress them.  We then conclude in section \ref{sec:conclusions}.

\section{The Concept}
\label{sec:concept}
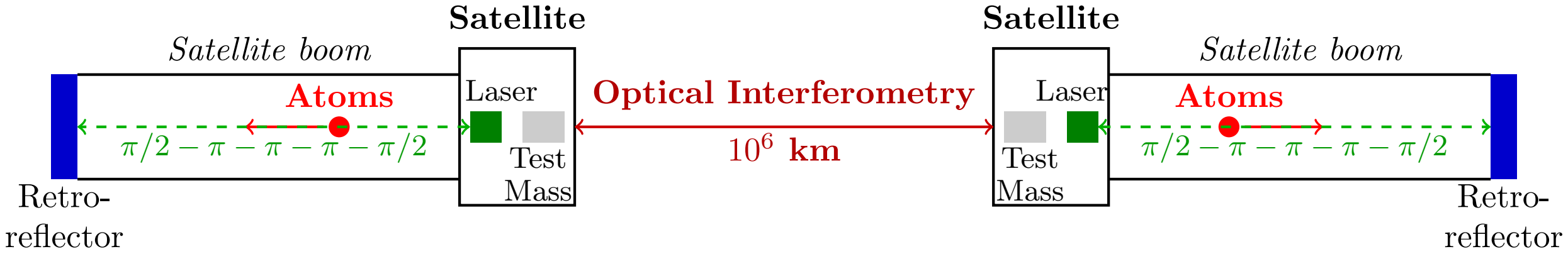
\begin{figure}[htbp]
\centering
\begin{tikzpicture}[scale=0.55]
    
    \begin{scope}[shift={(-2,0)}]
        
        \begin{scope}[shift={(-5,0)}]
            \fill[blue!80!black] (-9.0, 0.5) rectangle (-8.5, 2.5);
            \node[align=center] at (-8.75, -0.2) {Retro-\\reflector};

            \draw[thick, black] (-8.5, 2.5) -- (-1.2, 2.5);
            \draw[thick, black] (-8.5, 0.5) -- (-1.2, 0.5);
            \node[font=\itshape] at (-4.85, 3) {Satellite boom};

            \fill[red] (-3.5, 1.5) circle (0.2);
            \draw[->, thick, red] (-3.8, 1.5) -- (-5.3, 1.5);
            \node[red, align=center] at (-3.5, 2.1) {\textbf{Atoms}};

            \draw[thick] (-1.2, 0) rectangle (1.0, 3.0);
            \node at (-0.1, 3.6) {\textbf{Satellite}};
            
            \fill[green!50!black] (-1.0, 1.2) rectangle (-0.4, 1.8);
            \node at (-0.4, 2.2) {\small Laser};

            \fill[gray!40] (0.0, 1.2) rectangle (0.8, 1.8);
            \node[align=center] at (0.3, 0.6) {\small Test \\[-0.5ex] \small Mass};

            \draw[<->, thick, green!70!black, dashed] (-1.0, 1.5) -- (-8.5, 1.5);
            \node[green!60!black] at (-4.75, 1.1) {\small $\pi/2 - \pi - \pi - \pi - \pi/2$};
        \end{scope}

        \begin{scope}[shift={(5,0)}]
            \draw[thick] (-1.0, 0) rectangle (1.2, 3.0);
            \node at (0.1, 3.6) {\textbf{Satellite}};
            
            \fill[gray!40] (-0.8, 1.2) rectangle (0.0, 1.8);
            \node[align=center] at (-0.3, 0.6) {\small Test \\[-0.5ex] \small Mass};

            \fill[green!50!black] (0.4, 1.2) rectangle (1.0, 1.8);
            \node at (0.5, 2.2) {\small Laser};

            \draw[thick, black] (1.2, 2.5) -- (8.5, 2.5);
            \draw[thick, black] (1.2, 0.5) -- (8.5, 0.5);
            \node[font=\itshape] at (4.85, 3) {Satellite boom};

            \fill[red] (3.5, 1.5) circle (0.2);
            \draw[->, thick, red] (3.8, 1.5) -- (5.3, 1.5);
            \node[red, align=center] at (3.5, 2.1) {\textbf{Atoms}};

            \fill[blue!80!black] (8.5, 0.5) rectangle (9.0, 2.5);
            \node[align=center] at (8.75, -0.2) {Retro-\\reflector};

            \draw[<->, thick, green!70!black, dashed] (1.0, 1.5) -- (8.5, 1.5);
            \node[green!60!black] at (4.75, 1.1) {\small $\pi/2 - \pi - \pi - \pi - \pi/2$ };
        \end{scope}

        \draw[<->, thick, red!80!black] (-4.0, 1.5) -- (4.0, 1.5);
        \node[red!70!black, above] at (0, 1.6) {\textbf{Optical Interferometry }}; \node[red!70!black, below] at (0, 1.6){\textbf{$10^6$ km}};
        
    \end{scope}
\end{tikzpicture}
\caption{ Two satellites are separated by $\sim 10^6$ km, with the distance test masses in each satellite measured using an optical interferometer. The inertial nature of the test mass is established using atom interferometers at each satellite. To create this interferometer, structural booms are extended outward from each satellite. These booms are of length $\sim 10$ m and provide a shield from the Sun for the operation of the interferometer over $\sim 10^3$ s. The booms anchor a retro-reflector as well.  Ultra-cold atoms are deployed along these booms, and an outward-facing $\pi/2 - \pi - \pi - \pi - \pi/2$ multi-pulse laser sequence measures the non-gravitational acceleration of each satellite relative to its local atoms. This describes the principal atom interferometer needed to stabilize the test mass along the optical link between the satellites. Due to the rotation of the satellite axis, a smaller interferometer is also necessary to stabilize the test mass along the transverse direction, as described in sub-section \ref{subsubsec:transverse}. }
\label{fig:sat_boom_dual}
\end{figure}

We propose the main concept shown in figure \ref{fig:sat_boom_dual}.  We consider two satellites  separated by a LISA-like baseline $\sim 10^6$ km. Each satellite consists of a macroscopic test mass, with the distance between the test masses measured using a laser interferometer. We assume that one of the satellites is equipped with a local clock with fractional stability better than  $\sim 10^{-19}$ \cite{Marshall:2025ahl,kim2025atomic} (see sections \ref{sec:sensitivities} and \ref{sec:backgrounds}) over the measurement period $\sim 10^6$ s (the clocks are not shown in figure \ref{fig:sat_boom_dual}). A stable clock of this kind would allow the experiment to be operated along a single baseline with just two satellites. The absence of such stable clocks is not a major hurdle - a three-satellite configuration then is needed to cancel the local clock/laser noise using the time-delay interferometry.  In addition, each satellite contains  an atom source that can deliver $\sim 10^8$ ultra-cold atoms per second at temperatures $\sim 100$ pK \cite{Kovachy:2015ygf}. For concreteness, we take these to be Alkali atoms like Rb 85/87 - although implementations with clock atoms such as Sr-88 may also be possible (see section \ref{sec:variants}). Each satellite is equipped with a sun-shield that provides a shadow out to distances $\sim 10$ m. This can be provided through a retractable ``boom'' \cite{DSX}, or through $\sim \text{m}^2$ scale JWST-style shields \cite{Gardner_2023}. At the end of this $\sim 10$ m region, a retro-reflector is placed. This reflector will serve to provide the counter-propagating beam needed to perform beamsplitter and mirror pulses on the atom clouds. Since the cloud expands to $\sim$ few cm during the sequence, the retro-reflector must be flat enough that $k v_\perp^2 T^2/R \ll 1$ across the cloud to preserve contrast, where $R$ is the radius of curvature of the wavefront (mirror). This requires $\mu$m-scale flatness. Actuated mirrors, similar to those used in modern space telescopes, can maintain this. We also assume that the satellite contains a $\sim 1$ Gauss magnet that can provide a magnetic field $\sim 100$ nT over $\sim 10$ m distances. This will be necessary to stabilize the spin axis of the Rb atoms \cite{Dimopoulos:2008sv}.

The atoms will be trapped and cooled using the atom sources in the satellite. Upon preparation, they will be brought to the shadowed region using the laser on the satellite and the reflected beam from the retro-reflector. For concreteness, we assume that the atoms are brought to an initial distance $x_0 \sim 1-5$ m from the satellite. The choice of initial distance is dictated by the need to control backgrounds arising from shot-to-shot variations in the initial position and launch velocity of the atom cloud coupling to the gravity gradient from the satellite, as discussed in section \ref{sec:backgrounds}. Due to this background, once the atoms are placed at $x_0$, instead of the standard $\pi/2-\pi-\pi/2$ Mach-Zender interferometry sequence, they are subject to a $\pi/2-\pi-\pi-\pi-\pi/2$ sequence with the time between the mirror pulses determined by the algebraic result needed to cancel phase shifts from this initial position and velocity jitter (see section \ref{sec:backgrounds}). Upon completion of the final $\pi/2$ pulse, the phase shift can be read either by bringing the atom clouds back to the satellites, or by imaging the cloud using cameras located on the satellite as described in \cite{Dimopoulos:2008sv}. This phase shift measures  the relative acceleration between the inertial atom clouds and the test mass. These measurements are used to isolate the test mass from non-gravitational effects on timescales longer than the atom-interferometer sequence, enabling it to be used for low-frequency gravitational wave detection. In addition to this principal atom interferometer, due to the slow rotation of the optical link between the satellites, an atom interferometer that is $\approx 10^{-4} \times$ less sensitive and is operated in the direction transverse to this main optical link is also required (see sub-section \ref{subsubsec:transverse}).

With this basic concept, in the next section (section \ref{sec:sensitivities}), we discuss the hardware parameters of the interferometer setup that are necessary to detect expected gravitational wave signals in the $\mu$Hz band.

\section{Sensitivities}
\label{sec:sensitivities}
The gravitational wave sky in the $\mu$Hz band was studied in some detail by the $\mu$Ares collaboration to estimate the detector sensitivities that would be needed to have a high chance of detecting gravitational waves in the $\mu$Hz band. The expected characteristic strains $h_c$ from 100 $\mu$Hz to $\mu$Hz are fairly flat in frequency, ranging from $\sim 10^{-18}$ to $\sim 10^{-19}$. The required strain sensitivity is thus $\sim 10^{-15} /\sqrt{\text{Hz}}$ at $\mu$Hz to $\sim 10^{-17} /\sqrt{\text{Hz}}$ at $\sim 100 \, \mu$Hz. There are two primary issues that need to be addressed to achieve this sensitivity. First, the shot noise limit of the optical interferometer that is used to measure the distance between the two test masses must be small enough to detect this strain. This capability is determined entirely by the flux of photons that is transmitted over the baseline and is independent of the frequency of the signal. We will thus use the more aggressive $\sim 10^{-17} /\sqrt{\text{Hz}}$ strain sensitivity needed at 100 $\mu$Hz to establish the parameters needed for the optical interferometry. The second aspect of the detector is the sensitivity required of the local atom interferometer in order to stabilize the test mass. These demands are more stringent at $\mu$Hz than 100 $\mu$Hz. Thus, we will use the more stringent requirements at $\mu$Hz to discuss the atom interferometer technology. Ultimately, our goal is to establish a baseline set of numbers that will serve as a detector over the frequency band $\mu$Hz - 100 $\mu$Hz.

For photon shot noise, observe that a beam with input power $P_{\text{in}}\sim 10 $ nW, waist  $w \sim 0.1$ m operating at a wave-length $\lambda \approx 1 \, \mu$m over a baseline $L \sim 10^9$ m has a shot noise sensitivity of: 

\begin{equation}
h \approx \frac{10^{-17}}{\sqrt{\text{Hz}}} \left(\frac{\lambda}{\text{1} \, \mu m} \right)^{\frac{3}{2}} \sqrt{\frac{10 \text{ nW}}{\text{P}_{\text{in}}}} \left(\frac{0.1 \text{ m}}{w}\right)^2
\label{eqn:photonshotnoise}
\end{equation}
The parameters used in \eqref{eqn:photonshotnoise} can be reasonably achieved - this is a re-iteration of the fact that the bright gravitational wave strains at low frequencies implies that the difficulty of detecting these gravitational waves is not the metrological precision of the sensor, but rather the need to decouple the sensor from environmental noise. Notice that the baseline $L \sim 10^9$ m does not appear in this estimate since the satellites are beyond the Rayleigh range of the laser. In this limit, the gravitational wave signal increases linearly with $L$ (as long as we are within the wave-length of the gravitational wave, a case that is trivially true here). But, the photon flux decreases as $L^{-2}$, leading to a shot noise limit that is independent of $L$. 

While the photon shot noise is independent of $L$, the baseline does help with other technical sources of noise such as acceleration noise. A gravitational wave of strain $h$ at frequency $\omega$ causes an acceleration $\approxeq h L \omega^2$ over the baseline $L$. Local sources of noise, such as those due to random accelerations of the test masses must be either kept below or measured up to $\approx h L \omega^2$. A larger baseline is thus beneficial from the perspective of engineering such a test-mass. We will retain a baseline of around $L \approxeq 10^9$ m, keeping within the engineering requirements that are required to be achieved for the LISA mission. If the baseline can be increased, the acceleration stability required of the test mass will linearly improve. 

Instruments like LISA aim to reduce random accelerations of the test masses down to $h L \omega^2$ through careful engineering. In our proposed approach, we aim to measure the acceleration $a$ of this test mass relative to the cold atom cloud. The phase shift in an atom interferometer to an acceleration $a$ is $\sim k a T^2$ where $k$ is the momentum of the laser pulses driving the transition and $T$ the interrogation time (roughly the time between the beamsplitter and mirror pulses). Given the rapid scaling of the sensitivity with $T$, it is advantageous to operate the interferometer with as large a $T$ as possible. 

There are several limits on how big $T$ can be. This includes the lifetime of the atom cloud due to collisions with stray gas in the vacuum, the thermal expansion of the cloud resulting in an atom beam that becomes too big and the distance $\sim v_r T$ covered by the atom due to fact that the arms are given velocities $v_r \sim 1.2 \text{ cm/s}$ by the beam-splitter and mirror pulses (as appropriate).  The distance covered by the atom will cause it to move outside the shadow created either by the sunshields or the boom. The latter are necessary since solar photons are otherwise a major source of decoherence causing the atom cloud to be lost within $T\approx 0.1$ s \cite{Dimopoulos:2008sv}, much shorter than desired. Motivated by these considerations, we take $T \approx 500$ s. This also ensures that each atom interferometry and feedback sequence is shorter than the gravitational wave periods of interest.

In this time, atoms of mass $m_a$ ($\approx$ 100 GeV) cooled to a temperature $T_a \approx 100$ pK would expand to $\sqrt{T_a/m_a} \, T \approx 5$ cm. The vacuum outside the satellite in the shadow region where the interferometer is to be operated should be close to the ultra pure space vacuum (below $10^{-12}$ Torr). Conservatively, we assume that this region can be as pure as the vacuum quality around $\sim 10^{-10}$ Torr achieved by Gravity Probe B \cite{Everitt:2015qri} in the inner detection chamber of the satellite. With a collision cross-section $\sim 10^{-19} \text{ m}^2$, the mean collision time (assuming gas at $\sim 300$ K) is around 2000 s. This will be comparable to the overall interferometer operation time (due to the fact that we need a multi-loop sequence to suppress backgrounds, see section \ref{sec:backgrounds}) - but since the vacuum outside the satellite is likely to be significantly better than $10^{-10}$ Torr, this is not a real limit on the interferometer. With a recoil velocity $v_r \sim 1$ cm/s (as expected for a $2\hbar k$ Raman transition, which is all we will need as per \eqref{eqn:amophaseshift}), the interferometer operation region has a length of $\sim 10$ m (see section~\ref{sec:backgrounds}) - a distance that fits within the length span of the shadow. Such a compact design is a major engineering advantage of our proposed architecture. None of our estimates rely on Raman transitions in particular - $2\hbar k$ Bragg transitions, which avoid the differential AC Stark shift between internal states, give the same $v_r$.

With these parameters, the phase shift from an acceleration 

\begin{equation}
a_{GW} \approx h L \omega^2 \sim 4\times10^{-17} \frac{\text{m}}{\text{s}^2 \sqrt{\text{Hz}}} \left( \frac{h}{10^{-15} \sqrt{\text{Hz}}^{-1}} \right) \left( \frac{L}{10^9 \text{ m}}\right) \left(\frac{\omega}{2 \pi \, 10^{-6} \, \text{Hz}}\right)^2
\label{eqn:baseshift}
\end{equation}
 in the interferometer is: 
\begin{equation}
\Delta \phi \sim k a_{GW} T^2 \sim\left( \frac{k}{10^7 \text{ m}^{-1}}\right) \left( \frac{h}{10^{-15} \sqrt{\text{Hz}}^{-1}} \right) \left(\frac{L}{10^9 \text{ m}}\right)\left(\frac{\omega}{2 \pi\,  10^{-6} \text{ s}^{-1}}\right)^2 \left( \frac{T}{500 \text{ s}}\right)^2 \sim \frac{10^{-4}}{\sqrt{\text{Hz}}}
\label{eqn:amophaseshift}
\end{equation}
Note that due to the $\omega^2$ scaling of this phase shift, at higher frequencies (till 100 $\mu$Hz), the expected accelerations from the gravitational wave signals cause higher phase shifts than \eqref{eqn:amophaseshift}, even though the characteristic strains are lower. 

The atom interferometer parameters necessary to achieve \eqref{eqn:amophaseshift} are well within the scope of technology either demonstrated on the ground or are likely to be demonstrated within the next few years. For example, $k\sim 10^{7} \text{ m}^{-1}$ simply requires a 2 $\hbar k$ beamsplitter. This technology has been demonstrated on the ground many years ago. More recently, interferometers of this kind have also been deployed in space \cite{MAIUS}. Atom cooling at the level of 50 pK have also been terrestrially demonstrated \cite{Kovachy:2015ygf} and temperatures as low as 10 pK have been achieved in space \cite{China10pK}. A phase readout of $10^{-4} \sqrt{\text{Hz}}^{-1}$ is within the goals of the MAGIS-100 setup that aims to achieve phase resolutions as small as  $10^{-5} \sqrt{\text{Hz}}^{-1}$ \cite{Hogan:2015xla,MAGIS-100:2021etm}. Additional work is necessary to make the atom source technology space-qualified. Even with a smaller rate of $\sim 10^6$ atoms/s the acceleration sensitivity degrades by $\sim 10\times$, which can be recovered with factors of $\sim 2$--$3$ in the baseline, the interrogation time and the interferometer length. The numbers used here are benchmarks within a larger optimization space.

Before we conclude this section, it is worth commenting on the repetition rate needed for low frequency detection. We envisage interferometer interrogation times $T \sim $ 500 s, using atom sources that deliver fluxes $N_a \sim 10^8$ Hz. One way to operate this interferometer would be to produce clouds of $\sim 10^8$ atoms every second. Then, once every 500 s, we move all the produced atoms from inside the satellite to the point $x_0$ outside the satellite and run the interferometer on all the $\sim 500 \times 10^8$ atoms at once. The atoms need not be held in traps while waiting for the sequence to start. Each cloud can be released after preparation and left to float freely near $x_0$. And a final lensing pulse can recompress them if a smaller atom cloud size is needed. The process can be repeated after this interferometric sequence is performed. For low frequency detection, this measurement rate is well above the Nyquist rate.

\section{Backgrounds}
\label{sec:backgrounds}

The measurement concept needs to tackle two kinds of backgrounds - the first are backgrounds associated with the optical interferometric measurement and the second are issues that arise from the atom interferometric measurement necessary to stabilize the test mass. In this section we discuss both of these issues. 

\subsection{Optical Interferometry}
\label{subsec:opticalback}
The optical interferometric measurement is the measurement of the distance (and through it, the relative acceleration) between the test masses. The main backgrounds for this measurement are laser phase and frequency noise as well as pointing error. For the laser frequency noise, assume the following protocol is used to measure the distance between the satellites. Designate one of the satellites as the emitter satellite (which also hosts the stable clock) and the other as the receiver. The emitter satellite sends light to the receiver. Upon receipt, a local laser at the receiver sends the beam back to the emitter. The phase of this beam is locked to the phase received at the receiver. When this phase locked beam arrives back at the emitter, it is interfered with the local light at the emitter. In this scheme, a length change $\sim h L $ between the satellites produces a phase shift $\sim k h L $ in the light. Frequency noise $\delta k$ over the measurement bandwidth $\sim 1/\omega$  in the laser causes a phase drift $\delta k L $. Thus, the fractional stability of the laser frequency needs to be $\delta k/k \lessapprox h$ {\it i.e.} upon integrating over the bandwidth of the measurement, the fractional frequency stability needs to be smaller than the desired characteristic strain $h_c \sim 10^{-18} - 10^{-19}$. Frequency stability at this level can be provided if the emitter satellite is equipped with a local clock with this stability. Interestingly, optical clocks approaching this stability have been demonstrated terrestrially. If such clocks are deployed on the emitter satellite, this experiment will be able to detect gravitational waves with a single baseline. In the absence of such a clock, similar to LISA, the experiment would need three satellites to cancel laser frequency noise using common-mode cancellation. 

The laser beam needs to track the axis connecting the two test masses. Pointing errors $\delta \theta$ in this system cause distance changes $L \delta \theta^2$. Comparing this to the distance change $h_c L$, the integrated error on $\delta \theta$ over the measurement bandwidth must be smaller than $10^{-9} \sqrt{h_c/10^{-18}}$. Astrometric measurements, for example, at GAIA \cite{GAIA}, have demonstrated angular accuracy at the level of $\mu{\rm as} \sim 10^{-11}$ rad. These measurements could be used to  provide the desired rotational stability. 

\subsection{Atom Issues}
\label{subsec:atomback}
The local atom interferometer on each satellite needs to provide an inertial reference with an acceleration stability $\approx h L \omega^2$. The most challenging noise source is the coupling of jitter in the initial position and velocity of the atom cloud with the gravity gradient of the satellite. The mitigation of this noise source in a compact atom interferometer forces us to operate the interferometer in a multiloop $\pi/2 - \pi - \pi - \pi -\pi/2$ sequence. Thus, we first study this background and mitigation strategy. With this setup in mind, we then analyze other sources of noise such as the gravitational coupling of random satellite motion to the atom's trajectories, laser frequency/phase noise in the local laser system used to run this interferometer and rotational backgrounds. 

\subsubsection{Initial Position and Velocity Jitter}

The atoms are trapped in a trap of width $\delta x_T$ and have a thermal velocity $v_{th} \sim \sqrt{T_a/m_a}$. When an atom source produces $N_a$ atoms, the mean initial position and velocity of the cloud will fluctuate each time the atom cloud is produced. These fluctuations are of the order $\delta x_T/\sqrt{N_a}$ and $v_{th}/\sqrt{N_a}$, respectively. In the presence of the gravity gradient from a satellite of mass $M$, the acceleration noise from these fluctuations is $\sim \left(GM/x_0^3\right) \left(\delta x_T/\sqrt{N_a} \right)$ and $\sim \left(GM/x_0^3\right) \left(v_{th} T/\sqrt{N_a} \right)$.  Here $x_0$ is the initial position of the atom cloud relative to the satellite. Of these, the effect of the thermal velocity is more potent since it increases with interrogation time $T$. Assuming a $\sim 10^3$ kg satellite, an atom interferometer that is run using the standard Mach-Zender sequence using an atom source that produces atoms at a rate $N_a \sim 10^8 \text{ Hz}$  at 100 pK temperatures would need to bring the atoms out to distances $x_0\gtrapprox 30$ m before splitting the wave-function and initiating the interferometer sequence in order for this noise to be smaller than the desired acceleration noise \eqref{eqn:baseshift}. At this distance, the initial position $\delta x_T$ only needs to be known to within $\sim 0.1$ m. 

A shadowed region out to distances $\sim 30$ m is conceivable, given the kinds of booms and sunshields that have been discussed. In $\sim 10^3$ s, the physical distance travelled by the atom clouds is $\sim 10$ m. Thus, the physical length of the interferometer cannot be smaller than about 10 meters. It is interesting to ask if the length of the interferometer region could be reduced to $\sim 10$ m. In the standard Mach-Zender configuration, the gravitational gradient couples as $x_0^3$. A modest gain on $x_0$ can be obtained by increasing the distance between the satellites and increasing the number of atoms in the cloud so that its central positions are better defined. But, the engineering effort needed to achieve these tasks may be more complicated than the effort needed to realize a $\sim 30$ m shadow. 

A better way to reduce $x_0$ is to use multi-loop sequences \cite{Dimopoulos:2008sv,Dubetsky:2016nhg, Fixler:2007is} that are designed to cancel the linear coupling between these initial condition jitters and the gravity gradient of the satellite. These unwanted couplings are not unique to the case of the gravity gradient of the satellite - they also exist for canonical atom interferometer setups that are deployed in the gravity gradient of the Earth. In the latter case, there are well-known two loop $\pi/2-\pi-\pi-\pi/2$ and three loop $\pi/2-\pi-\pi-\pi-\pi/2$ sequences that cancel sensitivity to initial velocity (or position) and both initial velocity and position jitters.  The exact form of the coupling of these jitters to the gravity gradient of the satellite is different from their coupling to the gravity gradient of the Earth. In the latter case, the atoms are at a distance $x_0 \sim 6000$ km from the center of the Earth and the displacement of the atom trajectories is small compared to the radial separation. The effect of the Earth's potential on the atom trajectories can thus be treated perturbatively as a Taylor series in the trajectory. For the case of the satellite, this is not the case - the initial position of the atom $x_0$ from the satellite and the distance $v_r T$ over which the atom moves during the course of the interferometer are comparable to each other. Thus the analytic form of the noise term is different. An alternative is to shift the laser frequency between pulses \cite{Roura:2015xsa}, which also cancels the gradient coupling to initial conditions, as demonstrated in \cite{Overstreet:2017gdp,Asenbaum:2020era}. However, for our parameters the required frequency shift can be large and beyond practical reach (up to $\sim$ THz) because the gravity gradient of the satellite is large - this favors the multi-loop sequences here.

But, as discussed in Appendix \ref{appendix:loop}, for any given $x_0$, one can still find a two loop sequence of the form $\pi/2 - \pi - \pi-\pi/2$ where the time between the first $\pi/2 - \pi$ pulse is $T$, the $\pi-\pi$ pulse is $\left(1 + \alpha\right)T$ and the final $\pi - \pi/2$ pulse is $\alpha T$ that cancels the linear coupling between the initial velocity (or position) jitter and the gravity gradient. Similarly, one can also find a three loop sequence of the form $\pi/2 - \pi - \pi - \pi - \pi/2$ where the time between $\pi/2 - \pi$ is $T$, the first $\pi - \pi$ is $\alpha T$, the next $\pi - \pi$ is $\beta T$ and the final $\pi - \pi/2$ is $\left(1 - \alpha + \beta\right) T$ that cancels the linear coupling of both initial position and velocity jitter to the gravity gradient. Unlike the case of such multi-loop sequences that cancel the Earth's gravity gradient, the exact values of $\alpha$ and $\beta$ in this case depends upon the nominal initial position $x_0$, the recoil velocity $v_r$ and the duration $T$ (in particular, the dimensionless ratio $x_0/v_r T$). 

Assuming that the nominal launch velocity of the atoms is zero, the distance covered by the atoms during the course of the interferometry (and thus the length of the shadow region) is $x_0 + v_r \left(1 + \alpha\right)T$ in the case of the two loop sequence and $x_0 + v_r \left(1 + \beta\right) T$ for the three loop case. Following the algebra in appendix \ref{appendix:loop}, we present some values $\alpha$ and $\beta$ for a couple of examples. We take Rb-87 with a $2\hbar k$ beamsplitter, so that $v_r \approx 1.2$ cm/s, a satellite of mass $M \sim 10^3$ kg, and the phase sensitivity $\delta\phi \sim 1/\sqrt{N_a} \sim 10^{-4}~\text{rad}/\sqrt{\text{Hz}}$ of section~\ref{sec:sensitivities}. We aim for an acceleration sensitivity $\delta a \sim 4 \times 10^{-17}~\text{m}/(\text{s}^2\sqrt{\text{Hz}})$. For the two loop sequence, we choose the root that cancels the velocity jitter and keep $x_0 \approx 5$ m to suppress the remaining position-jitter coupling. Reaching this sensitivity then requires $T \approx 450$ s, for which $\alpha \approx 1.3$. The signal phase is $k a T^2(1-\alpha^2) \approx 0.8 k a T^2$. The operation length is $x_0 + v_r(1+\alpha)T \approx 18$ m and the total duration is $2(1+\alpha)T \approx 2100$ s. The residual position-jitter noise is $(GM/x_0^3)\,\delta x_T/\sqrt{N_a}$, which stays below the target if $\delta x_T \lesssim 1$ mm. The three loop sequence cancels both jitters and thus allows the cloud to start much closer to the satellite. With $x_0 \approx 1$ m and $T \approx 65$ s, we find $\alpha \approx 4.6$ and $\beta \approx 10.6$. The signal phase is $k a T^2(1+2\beta-2\alpha\beta+\beta^2) \approx 40 k a T^2$, which gives the same $\delta a \sim 4\times10^{-17}~\text{m}/(\text{s}^2\sqrt{\text{Hz}})$. The operation length is $x_0 + v_r(1+\beta)T \approx 10$ m and the total duration is $2(1+\beta)T \approx 1500$ s, shorter than the $\sim 2000$ s collision time estimated in section~\ref{sec:sensitivities}. During this time a 100 pK cloud expands to $\sim 0.1$ m. There are many choices in this trade-space, for example the choice of $x_0$ and $T$. However, the three loop sequence is more likely to reduce the size of the interferometer region, since it allows a smaller $x_0$ without the initial jitter of the cloud coupling to the gravity gradient of the satellite at leading order. A complementary approach to further shorten the interferometer region, while still canceling the coupling of both initial jitters to the gravity gradient, is to reverse the direction of one of the loops of the three loop sequence. Extra (velocity-selective) Bragg transitions are used to impart a common kick on both arms where they overlap. Unlike the beamsplitter and mirror pulses, which act differentially on the two arms, this kick leaves the arm separation and the form of the signal response unchanged and only turns the center of mass of the cloud around, so that subsequent loops run in the opposite direction (for example, a first loop toward the satellite followed by two loops away from it). The interrogation times can thus stay long within a shorter region, with the loop timings re-solved for the new trajectory. Similar acceleration sensitivity can be reached in about $2\times$ shorter total interferometer length. With these loop sequences, the remaining error from these stochastic jitters are second order effects $\sim \frac{GM}{x_0^4} \frac{\delta x_T^2}{\sqrt{N_a}}$ {\it etc}. For these, the most dangerous terms occur when the atoms are closest to the satellite - {\it i.e.} for the first $T \approx $ 65 s interrogation period when one of the clouds is at $x_0 \approx $ 1 m. Since the total acceleration signal is $\approx 40 \times$ the naive scaling $k a T^2$, we want $\frac{1}{40}\frac{GM}{x_0^4} \frac{\delta x_T^2}{\sqrt{N_a}}$ to be below \eqref{eqn:baseshift} - this requires $\delta x_T \lessapprox 1$ cm. In this $\approx 65$ s, the spread of the cloud due to the transverse thermal velocity is also below $\sim 1$ cm - thus, second order thermal velocity corrections are sub-dominant to noise introduced by the position spread of the atom cloud. 

\subsubsection{Satellite Position Jitter}

Random accelerations $\vec{a}_s$ of the satellite will gravitationally couple to the atom, preventing the atom from acting as an environmentally isolated inertial reference. However, as pointed out in \cite{Ebadi:2026cyw}, since the only source of non-inertial motion in this system is the random acceleration of the satellite, for any set of atom interferometer parameters, the resultant phase shift in the experiment is of the form: 

\begin{equation}
    \Delta \phi_1 = \vec{k}_{\text{eff}}.\left(\vec{a}_s +\vec{I}_1\left(\vec{a}_s\right) \right)T^2
    \label{eqn:sphericalcow}
\end{equation}
In \eqref{eqn:sphericalcow}, $\vec{I}_1$ is a known transfer function that gravitationally couples the position fluctuations of the satellite (through the acceleration $\vec{a}_s$) to accelerations of the interferometer.  Given this known transfer function, the acceleration of the satellite can be obtained. For this measurement protocol to work, we assume that the retro-reflector is either rigidly attached to the satellite or that its position is fixed relative to the satellite using a separate optical interferometer. This is necessary so that the accelerations of the satellite and the retro-reflector are common, providing a single channel for this noise to enter the interferometer. The position lock between the satellite and the retro-reflector must be as good as the desired position sensitivity of the setup - thus it must be as good as the position shift from the acceleration \eqref{eqn:baseshift} which leads to displacements $\sim 10^{-11} \text{m}/\sqrt{\text{Hz}}$ over time scales $\sim 10^3$ s. This stability can potentially be achieved by comparing the distance to the retro-reflector with a thermally stabilized reference cavity. For example, we can consider a reference cavity of length 1 mm made of expansion class 0 Zerodur material that has a thermal coefficient of expansion $\sim 10^{-8}/\text{K}$. With temperature stability $\sim \text{K}/\sqrt{\text{Hz}}$, the length of this cavity is stable to $\sim 10^{-11} \text{ m}/\sqrt{\text{Hz}}$. Since the atom interferometer is read out once per $\sim 10^3$ s sequence, satellite acceleration noise above $\sim$ mHz could alias into the band. This noise can be up to $\sim 10^{-14}~\text{m}\,\text{s}^{-2}/\sqrt{\text{Hz}}$ around mHz (\ $\sim$ nm$/\sqrt{\text{Hz}}$ in displacement) \cite{LISAPathfinder:2018sdh}. However, it can be subtracted via a differential measurement scheme: each atom interferometer measures $a_{\rm atom}-a_{\rm sat}$, so the difference between the two satellites is $(a_{{\rm atom},1}-a_{{\rm atom},2})-(a_{{\rm sat},1}-a_{{\rm sat},2})$, and the second term is measured independently at high cadence by the optical link between the satellites.

\subsubsection{Local Laser Stability}
At every interaction point, laser phase noise enters the interferometer in the combination $\delta \Phi_S - \delta \Phi_R$ where $\delta \Phi_S$ is the noise on the laser phase front from the satellite and $\delta \Phi_R$ is the noise on the phase front from the retro-reflector. Since both of these are emitted from the same laser, the noise will mostly cancel. But, due to the finite light travel time $l \sim 10$ m between the satellite and the retro-reflector, there will be an uncanceled contribution. Drift $\delta k$ in the laser frequency causes noise $\sim \delta k \, l$, which must be smaller than $10^{-4}/\sqrt{\text{Hz}}$ for $l \approx 10$ m. The laser thus needs to have a frequency stability  $\approx \text{ kHz}/\sqrt{\text{Hz}}$. 

\subsubsection{Rotational Stability}
\label{subsubsec:rotation}

The satellite is expected to be in a solar orbit and thus the laser axis will be rotating with a frequency $\omega_{O} \approx 2\pi \left(3 \times 10^{-8}\right) \text{ Hz}$. If the laser axis is not servoed to track the atom cloud, jitter in the transverse thermal velocity of the cloud will cause a Coriolis acceleration $\sim \omega_O v_{th}/\sqrt{N_a} \approx 10^2 a_{GW}$. The simplest way to deal with this issue is to thus servo the laser axis so that it remains inertial. The residual Coriolis acceleration in this case is $\delta \omega v_{th}/\sqrt{N_a}$, where $\delta \omega$ is the precision of the rotation servo, which implies $\delta \omega/\omega_O \lesssim10^{-2}$. In the $\sim 1500$ s interferometer operation time, the drift in the atom cloud that is $l\sim 10$ m away due to this rotation is very small $l\omega_OT\lesssim 5$ mm. Centrifugal accelerations are suppressed by the small baseline $\sim 10$ m - these are negligible compared to the pointing error requirements needed to operate the laser link between the satellites. 

\subsubsection{Transverse Interferometer}
\label{subsubsec:transverse}

The rotation of the two satellite constellation around the Sun implies that the optical link between the satellites will rotate over the course of the experiment. The acceleration of the test mass along the line of sight thus needs to be stabilized to the required level \eqref{eqn:baseshift}. This can be achieved by having two local interferometers on each satellite, stabilizing the accelerations of the test mass along both directions. If the axes of these interferometers do not rotate, then both interferometers will need to  achieve similar performance parameters to provide the required stability along the optical link. 

Since the rotation rate around the Sun is $\approx 3 \times 10^{-8}$ Hz and the interferometer operation times are $\approx 10^3$ s, the demand on the second interferometer can be relaxed if the axis of the primary interferometer is slowly rotated so that it aligns with the optical link. To avoid the Coriolis effects discussed above (in sub-section \ref{subsubsec:rotation}), it is likely most useful to perform these rotations after the $\approx 10^3$ s interrogation time of each measurement sequence of the interferometer. Due to this alignment, the effects of transverse accelerations on the optical link axis are suppressed by the angle $\theta_T \sim \omega_O T \sim 10^{-4}$. The interferometer that stabilizes the transverse direction can thus be $\sim 10^{-4}$ times less sensitive. Due to the $T^2$ scaling of the acceleration sensitivity, the transverse interferometer only needs to operate for $\sim 10$ s to achieve comparable sensitivity. During this time, the atoms travel a distance of a few cm, making the interferometer region compact. 
The reduced sensitivity also alleviates the impacts of the coupling of the satellite's gravity gradient to jitter in the initial position and velocity of the atom cloud. For example, as long as the initial position $\delta x_T$ of the atom cloud is controlled to within $\sim$ cm, the coupling of the position jitter to the satellite's gravity gradient is smaller than \eqref{eqn:baseshift} even when the launch position $x_0 \approx 1$ m. It can also be similarly checked that jitter from the thermal velocity of the cloud is also irrelevant even with the cloud being launched at $x_0 \sim 1$ m. Given the reduced sensitivities needed for the transverse interferometer, it might thus be advantageous to slowly rotate the axis of the interferometer during the course of the experiment.

\section{Variants}
\label{sec:variants}

In the above, we focused on using atom interferometers with alkali atoms to provide the inertial references necessary to stabilize the test masses. These require the use of retro-reflecting mirrors located at the end of the $\approx 10$ m operating length of the interferometer. We also required the use of a separate stable clock on one of the satellites to provide a timing reference. It is interesting to ask if these requirements can be relaxed, or modified.

One possibility is to increase the baseline from $\sim 10^9$ m to 1 AU. This increases the relative acceleration between the test masses from the gravitational wave. Consequently the interferometer needs to be operated for a shorter time to reach the desired sensitivity. Additionally, we can tolerate a larger coupling between the initial position and velocity jitter with the gravity gradient of the satellite. Let us assume that the atom source delivers 100 pK atom clouds with a flux $N_a \approx 10^8$ Hz and that the initial positions of the cloud is known to within  $\delta x_T \lessapprox 1$ cm. With these parameters, it can be checked that for a 1 AU baseline, the noise from the position and velocity jitter is below the shot noise as long as the interferometry is initiated at a distance $x_0 \gtrapprox 3$ m. This is true even using the standard Mach-Zender sequence.  Moreover, the shorter (by a factor of 10) operation time implies that the atoms only travel a distance of 1 m during the interferometer, allowing a compact setup. Although the baseline of this setup is comparable to $\mu$Ares, the use of atom interferometers enables gravitational wave detection with a single baseline. It also does not require improvements in test mass stability by a factor of $\mathcal{O}\left(100\right)$ beyond what LISA Pathfinder has demonstrated at $\mu$Hz frequencies. However, this scheme does require the development of appropriate space qualified atom sources and clocks. 

A second possibility is to use optical clock atoms instead of Alkali elements. The transitions in these systems can be driven without the need for a retro-reflecting mirror. We consider two example systems. The first is Sr-87. The main challenge with this atom is that the lifetime of the excited state is 167 seconds \cite{dolde2025direct}. This system is thus likely to be of limited use if the baseline is only $10^9$ m since that setup likely requires the interferometer to operate for $\sim 2000$ s. It might however be worth considering such a setup if the baseline is increased to 1 AU where the required acceleration sensitivity can be achieved with $\sim 100$ s interrogation times. The second example is Sr-88. The excited state lifetime in this case is extremely long and thus if the transition can be driven, this atom can also be used to operate the interferometer. For Sr-88, it has recently been shown that three photon collinear processes can be used to drive the interferometry with all the laser beams oriented in the same direction \cite{Carman:2024nee}. This would eliminate the need for a retro-reflector. However, the transition requires a magnetic field $\sim 1$ Gauss. If Sr-88 is  used with the shorter $10^9$ m baseline, the interferometer region is $\mathcal{O}\left(10\right)$ m. Thus, instead of a retro-reflecting mirror, the setup would have to provide a suitable magnetic field at the locations where the atoms are expected to interact with the light. This could be provided either using a magnet housed at the satellite, or smaller magnets that are located at appropriate locations providing large localized fields. 

\begin{figure}[htbp]
\centering
\begin{tikzpicture}[scale=0.55]

    \draw[thick] (-3.0, -2.5) rectangle (3.0, 2.5);
    \node at (0, 3.1) {\textbf{Satellite}};

    \draw[thick, black] (-10.0, 1.0) -- (-3.0, 1.0);
    \draw[thick, black] (-10.0, -1.0) -- (-3.0, -1.0);
    \node[font=\itshape] at (-6.5, 1.5) {Left boom};

    \draw[thick, black] (3.0, 1.0) -- (10.0, 1.0);
    \draw[thick, black] (3.0, -1.0) -- (10.0, -1.0);
    \node[font=\itshape] at (6.5, 1.5) {Right boom};

    \fill[orange!50!black] (-1.8, -1.8) rectangle (1.8, -0.8);
    \node[white, font=\small] at (0, -1.3) {\text{Atom Source}};

    \fill[green!50!black] (-1.2, 0.8) rectangle (1.2, 1.8);
    \node[white, font=\small] at (0, 1.3) {\textbf{Laser}};

    \draw[ultra thick, blue!50!white] (-0.5, -0.5) -- (0.5, 0.5);
    \node[align=center, font=\scriptsize] at (0, -0.6) {Beam Splitter};

    \draw[->, thick, green!70!black, dashed] (0, 0.8) -- (0, 0);
    
    \draw[->, thick, green!70!black, dashed] (0, 0) -- (-10.0, 0);
    \node[green!60!black, above] at (-7.5, 0.1) {\small Laser Beam};

    \draw[->, thick, green!70!black, dashed] (0, 0) -- (10.0, 0);
    \node[green!60!black, above] at (7.5, 0.1) {\small Laser Beam};

    \fill[red] (-4.5, 0) circle (0.2);
    \draw[->, thick, red] (-4.8, 0) -- (-6.3, 0);
    \node[red, align=center] at (-4.5, 0.6) {\textbf{Atoms}};

    \fill[red] (4.5, 0) circle (0.2);
    \draw[->, thick, red] (4.8, 0) -- (6.3, 0);
    \node[red, align=center] at (4.5, 0.6) {\textbf{Atoms}};

\end{tikzpicture}
\caption{Differential clock setup in a single satellite. The satellite houses an atom source and a central laser system. A beam splitter divides the laser beam, sending pulses simultaneously down both the left and right structural booms. Atom clouds are launched outwards along both booms. Operating dual atom interferometers along the same axis but with opposite momentum transfer directions enables the common-mode rejection of the local laser's frequency and phase noise while preserving the low-frequency acceleration signal.}
\label{fig:diffclock}
\end{figure}
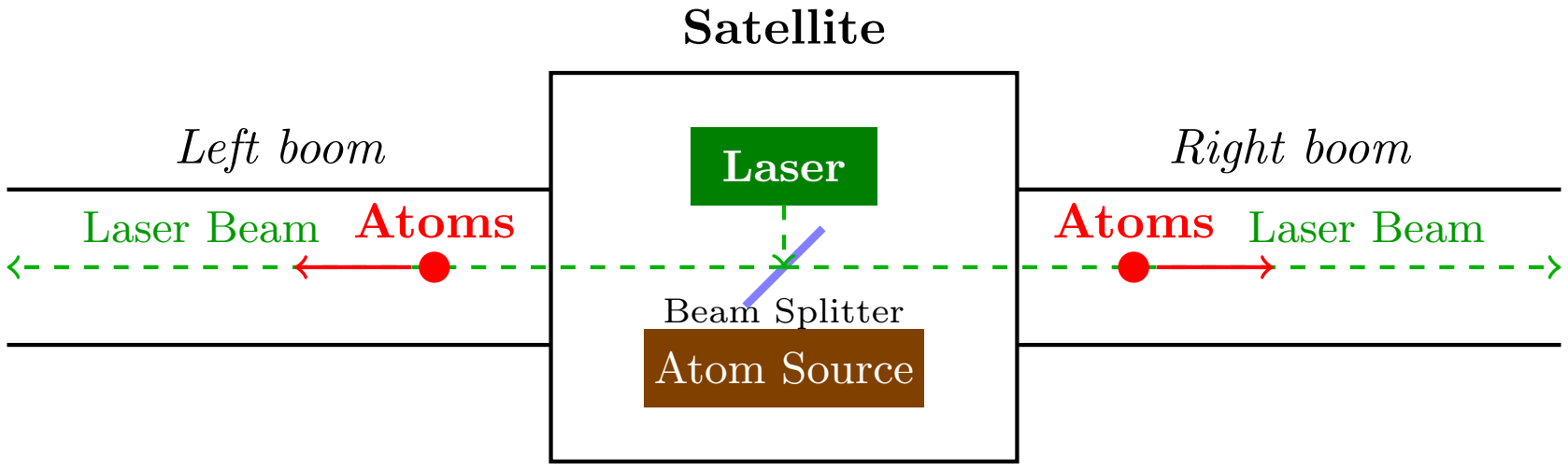

In both (Sr 87 or 88) of these optical clock setups, the frequency/phase noise from the local laser needs to be cancelled. To do so, we need to run another atom interferometer with the same local laser so that the frequency/phase noise is common to both interferometers. The differential measurement between these interferometers needs to cancel the noise from the laser but preserve the low frequency acceleration signal between the platform and the atoms. This can be done by using the same laser to run two interferometers that are operated along the same axis, but with the direction of momentum transfer from the laser being oriented in opposite directions as shown in figure \ref{fig:diffclock}. 

In this configuration, the phase shift from the acceleration $\vec{a}_S$ of the satellite is the scalar $\propto \vec{k}.\vec{a}_S T^2$. In the configuration shown in figure \ref{fig:diffclock}, $\vec{k}$ has the opposite sign for the two atom interferometers and they both couple to the same acceleration $\vec{a}_S$ of the platform. Meanwhile, the scalar laser phase noise $\delta \phi_L$ adds to both interferometers identically. The differential phase-shift between these two interferometers is thus free of laser phase noise while retaining the acceleration signal. Thus, while the use of the clock atoms eliminates the need for a retro-reflecting mirror, it requires the use of an additional atom interferometer and suitable magnetic fields to drive the transitions. 

\begin{figure}[htbp]
\centering
\begin{tikzpicture}[scale=0.65, every node/.style={transform shape}]

    \begin{scope}[shift={(6, 0)}]
        \draw[thick, fill=white] (-1.5, -2) rectangle (1.5, 2);
        \node at (0, 2.4) {\Large \textbf{Satellite}};
        
        \fill[green!50!black] (-1.2, -0.8) rectangle (1.2, 0.8);
        \node[white, align=center, font=\large] at (0, 0) {\textbf{Primary} \\ \textbf{Laser}};

        \draw[thick, black] (-1.5, 1.5) -- (-7, 1.5);
        \draw[thick, black] (-1.5, -1.5) -- (-7, -1.5);
        \node[font=\itshape, above] at (-4.25, 1.5) {Satellite boom};

        \fill[red] (-3, 0) circle (0.25);
        \node[red, below] at (-3, -0.3) {\textbf{Atom ($x_0$)}};
        
        \fill[red] (-5.5, 0) circle (0.25);
        \node[red, below] at (-5.5, -0.3) {\textbf{Atom ($x_1$)}};

        \draw[->, ultra thick, green!70!black, dashed] (-1.2, 0) -- (-7, 0);
    \end{scope}

    \draw[->, ultra thick, green!70!black, dashed] (-1, 0) -- (-4.5, 0);
    \node[align=center] at (-2.75, 1) {\textbf{Long Baseline} \\ $\gtrapprox 10^9$ m};
    
    \draw[thick] (-2.9, 0.5) -- (-3.1, -0.5);
    \draw[thick] (-2.6, 0.5) -- (-2.8, -0.5);

    \begin{scope}[shift={(-6, 0)}]
        \draw[thick, fill=white] (-1.5, -2) rectangle (1.5, 2);
        \node at (0, 2.4) {\Large \textbf{Satellite}};
        
        \fill[green!50!black] (-1.5, -0.8) rectangle (1.5, 0.8);
        \node[white, align=center, font=\large] at (0, 0) {\textbf{Phase Locked} \\ \textbf{Laser}};

        \draw[thick, black] (-1.5, 1.5) -- (-7, 1.5);
        \draw[thick, black] (-1.5, -1.5) -- (-7, -1.5);
        \node[font=\itshape, above] at (-4.25, 1.5) {Satellite boom};

        \fill[red] (-3, 0) circle (0.25);
        \node[red, below] at (-3, -0.3) {\textbf{Atom ($x_0$)}};
        
        \fill[red] (-5.5, 0) circle (0.25);
        \node[red, below] at (-5.5, -0.3) {\textbf{Atom ($x_1$)}};

        \draw[->, ultra thick, green!70!black, dashed] (-1.2, 0) -- (-7.5, 0);
    \end{scope}

\end{tikzpicture}
\caption{Dual MAGIS-style atom interferometer configuration operated without macroscopic test masses. The primary laser on the right satellite drives local clock atom transitions and transmits light across a $\gtrapprox 10^9$ m baseline. The left satellite receives this light and mixes it with a local source to produce a collinear, phase-locked beam that drives a second set of interferometers. On both satellites, structural booms extend to the left to host two pairs of interferometers (at positions $x_0$ and $x_1$) to measure and cancel local gravity gradients via differential measurement. Random motions of the optical elements are canceled if the optical elements are collinear with the atoms. }
\label{fig:dualMAGIS}
\end{figure}
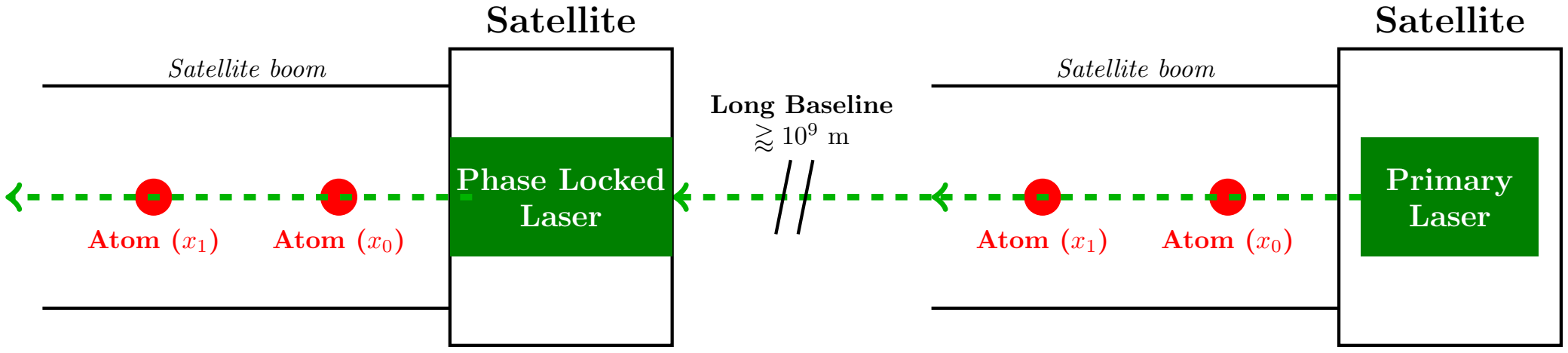

A final possibility that is worth mentioning is to eliminate the macroscopic test mass completely and use clock atoms both as inertial sensors and clocks simultaneously, very much in spirit with the MAGIS proposal \cite{Hogan:2015xla}. In this concept, we have two satellites separated by a long baseline ($\gtrapprox 10^9$ m). Each satellite hosts an atom interferometer that is operated on a clock atom such as Sr 87 or Sr 88. A laser on one satellite drives the atomic transitions on the atom interferometer near it. This light is collected at the distant satellite. The intensity of this light at the distant satellite is too low to drive atomic transitions. But, upon receipt, it is mixed with a local source at the distant satellite and this local source produces a high intensity beam that is phase locked with the received beam. This intense local light is used to drive an atom interferometer that is located next to the distant satellite. Laser phase noise in this setup is cancelled. However, in this setup, since there is only one measurement channel, the gravitational coupling of the position fluctuations of each satellite is still retained in the differential signal. This can be tackled by operating another such pair of interferometers, as shown in figure \ref{fig:dualMAGIS}. Here, we place one pair of interferometers whose initial positions are at a distance $x_0$ relative to the local satellite and another at a distance $x_1$.  Since the gravity gradient at these two positions is $\mathcal{O}\left(1\right)$ different while the gravitational wave signal is nearly the same, the differential measurement between these two pairs of interferometers can be used to extract the signal. 

An additional challenge for this concept is the need to control Coriolis acceleration noise arising from the shot to shot fluctuations in the transverse velocity of atom clouds. In the other concepts considered in this paper, the laser axis that runs the interferometer could be servoed to remain inertial. This was possible because the separation between the laser and the atoms was small. But, in this concept, the baseline is large and thus the distant satellite will drift  $\sim 100$ km away from the central laser axis in the $\mathcal{O}\left(10^3\right)$ s interrogation time. Meanwhile, the beam from the laser is spread out to distances $\sim$ km. Thus, the servoed laser will not even hit the distant satellite. Consequently, a different mechanism to suppress these Coriolis accelerations is necessary. Several paths are possible. The Coriolis acceleration is $\sim 10^{-15} \left(\text{m/s}^2 \sqrt{\text{Hz}}\right) \sqrt{T_a/\left(100 \text{ pK}\right)} \sqrt{10^8 \text{ Hz}/{N_a}}$, a factor of 100 larger than \eqref{eqn:baseshift}. It can conceivably be handled through a combination of factors: increasing the baseline between satellites, cooling the atoms and increasing the number of atoms in the cloud. Another path that could be considered is to use  multi-loop sequences that cancel the Coriolis acceleration while preserving the gravitational wave signal. However, the known ``double diamond" sequence that cancels  the Coriolis acceleration also cancels low frequency accelerations whose periods are much longer than the interrogation time of the interferometer \cite{Dimopoulos:2008sv}. Unfortunately, unlike the higher frequency MAGIS concept, this low frequency experiment operates in this suppressed regime. Additional methods to cancel this noise while retaining the signal would thus need to be invented. One promising direction is to apply  potentials along the transverse direction to shift the transverse positions and velocities of the atom cloud. These potentials would be similar to the harmonic potentials used to cool the beam \cite{Kovachy:2015ygf}. Changing the transverse position and velocity of the atoms would make it possible to cause time variation in the Coriolis acceleration without affecting the longitudinal low frequency acceleration, potentially opening a new path towards suppressing Coriolis effects. We  leave the further development of this concept for future work.

\section{Conclusions and Future Directions}
\label{sec:conclusions}
Atom interferometry appears to offer a promising path to search for gravitational waves in the micro-Hz frequency. This technology has been previously considered for detection in the deci Hz band. At this higher frequency, since expected gravitational wave strains are very small, the atom interferometric concepts need to overcome significant metrological hurdles. This includes for example the need to use large momentum transfer beam splitters and operate atom sources with a large repetition rate in order to sample the higher frequency signals at the Nyquist rate. In contrast, the challenge at the micro Hz frequency is fundamentally one of stability of the test masses used to detect these waves. The astrophysically expected strains of gravitational waves are considerably brighter at micro Hz frequencies than in the deci Hz regime. This makes it possible for atom interferometers to detect such waves with well demonstrated atom-optics technology. Moreover, the long period of the wave implies that the atom sources can work at more comfortable operation periods. 

One of the key conclusions of this work is the existence of multi-loop sequences that cancel the linear coupling between the initial position and velocity jitter of the atom clouds to the gravity gradient of the satellite. This enables a more compact interferometric region and this could be of significant importance for satellite based measurements. This protocol can also be used to suppress this noise for gravitational wave detection between nHz - $\mu$Hz where atom interferometers were proposed as inertial references to stabilize macroscopic test masses for detection in this band \cite{Ebadi:2026cyw}. 

Our proposal motivates the development of space qualified atomic clocks and interferometers. In fact, even if atom interferometers are ultimately not used as a way to stabilize test masses, it is still the case that space qualified atom clocks that achieve the stability levels demonstrated on the ground can be of significant importance for low frequency satellite based gravitational wave detection. This is because the use of such clocks would enable single baseline gravitational wave detection, eliminating the need for a third satellite. This would decrease the complexity of such missions and potentially even enable them to have longer ({\it i.e.} 1 AU) baselines, alleviating the requirements on noise suppression.

\section*{Acknowledgments}
We thank Tim Kovachy,  Jason Hogan and Chris Overstreet for useful discussions. This work was supported by the U.S.~Department of Energy~(DOE), Office of Science, National Quantum Information Science Research Centers, Superconducting Quantum Materials and Systems Center~(SQMS) under Contract No.~DE-AC02-07CH11359.  S.R.~is supported in part by the U.S.~National Science Foundation~(NSF) under Grant No.~PHY-1818899.
S.R.~is also supported by the Simons Investigator Grant No.~827042. R.E. is supported by the John Templeton Foundation Award No. 63595, the University of Delaware Research Foundation, and NSF Grant No. PHY-2515007.

\begin{appendices}
\section{Multi-loop Sequence}
\label{appendix:loop}
Here we describe how to find $\pi/2 - \pi - \pi - \pi/2$ and $\pi/2 - \pi - \pi - \pi - \pi/2$ pulses that cancel the linear coupling between initial position and velocity jitter of the atom clouds with the gravity gradient of the satellite. We will work in the limit where the gravitational effects of the satellite are small - thus the phase shifts from this gravitational field can be treated as a perturbation on the flat space trajectories of the atoms. 

In an atom interferometer, the total accumulated phase $\Delta \phi$ is the sum of the propagation phase (the action integral evaluated along the atomic trajectories), the laser phase imprinted during the atom-light interactions and a separation phase that can exist if the atom trajectories do not close in the presence of a perturbation. In perfect flat space, the classical trajectories form a closed loop, yielding a net zero phase difference. When a weak gravitational potential $U(x)$ is introduced, the principles of variational calculus dictate that evaluating the action along the unperturbed flat-space trajectories yields a vanishing first-order variation with respect to the path. Consequently, the change in the propagation phase precisely cancels the kinematic modification to the laser phase caused by the gravitationally displaced atom positions. The leading-order phase shift is therefore given entirely by the difference of the perturbing gravitational potential integrated over the exact, unperturbed flat-space trajectories of the two arms:
\begin{equation}
\Delta \phi_{\text{grav}} \approx - m_a\int_{0}^{T_f} \left[ U(x_A(t)) - U(x_B(t)) \right] dt
\label{eqn:perturbphase}
\end{equation}
For a satellite of mass $M$, the perturbing potential is $U(x) = -GM/x$. To streamline the analysis, we assume the atoms are launched from an initial position $x_0$ with a nominal launch velocity of zero. The atoms only change coordinate positions when imparted with the recoil velocity $v_r$ from the laser pulses. In this configuration, we  calculate the phase shift after the final beamsplitter at the slow port. The separation phase at this port is identically zero since the launch velocity is zero and thus the entire phase shift arises from a combination of propagation and laser phase, which evaluates to \eqref{eqn:perturbphase}.

\subsection*{Two-Loop Sequence for Velocity Jitter Cancellation}
To cancel the linear coupling of the initial velocity jitter $\delta v$ to the gravity gradient, we construct a four-pulse, two-loop sequence of the form $\pi/2 - \pi - \pi - \pi/2$. (An analogous mathematical procedure can be applied to isolate and cancel solely the launch position jitter $\delta x$). We parameterize the interrogation intervals between the pulses as $T_1 = T$, $T_2 = (1+\alpha)T$, and $T_3 = \alpha T$, yielding a total sequence duration of $T_f = 2(1+\alpha)T$. 

The unperturbed flat-space trajectories for the upper arm ($x_A(t)$) and lower arm ($x_B(t)$) are constructed piecewise from intervals of rest at $x_0$ and intervals of motion at $v_r$. To first order, an initial velocity jitter $\delta v$ modifies these paths uniformly as $x_{A,B}(t) \rightarrow x_{A,B}(t) + \delta v \, t$. The gravitational phase shift due to the satellite is:
\begin{equation}
\Delta \phi_{\text{grav}} = \frac{k_{\text{eff}}}{v_r} GM\int_{0}^{T_f} \left( \frac{1}{x_A(t)} - \frac{1}{x_B(t)} \right) dt
\end{equation}
To decouple this phase from the velocity jitter, we enforce the cancellation condition:
\begin{equation}
\frac{\partial \Delta \phi_{\text{grav}}}{\partial (\delta v)} = 0
\end{equation}
While evaluating this derivative and setting it to zero yields an exact geometric root for $\alpha$ that suppresses the velocity noise, this asymmetric loop structure retains sensitivity to a constant low-frequency acceleration $a$. A perturbative calculation for a constant acceleration field yields an unsuppressed signal phase shift $\Delta \phi_{\text{sig}} \propto -k_{\text{eff}} a T^2 f(\alpha)$, preserving the ability to detect the gravitational wave.

\subsection*{Three-Loop Sequence for Simultaneous Position and Velocity Jitter Cancellation}
Because both $\delta x$ and $\delta v$ contribute significantly to the noise budget at $\mu$Hz frequencies, we must simultaneously cancel both couplings. This requires an additional temporal degree of freedom, achieved via a five-pulse, three-loop sequence: $\pi/2 - \pi - \pi - \pi - \pi/2$. We parameterize these intervals as $T_1 = T$, $T_2 = \alpha T$, $T_3 = \beta T$, and $T_4 = (1-\alpha+\beta)T$. This specific parametrization ensures that the arms close in flat space with a total duration $T_f = 2(1+\beta)T$.

The trajectories are perturbed by both jitters simultaneously such that $x_{A,B}(t) \rightarrow x_{A,B}(t) + \delta x + \delta v \, t$. The simultaneous cancellation conditions are:
\begin{equation}
\frac{\partial \Delta \phi_{\text{grav}}}{\partial (\delta x)} = 0 \quad \text{and} \quad \frac{\partial \Delta \phi_{\text{grav}}}{\partial (\delta v)} = 0
\end{equation}
Evaluating these integrals and their derivatives generates a system of algebraic equations for $\alpha$ and $\beta$. For a low-frequency gravitational wave generating a quasi-constant acceleration $a$, this optimized sequence produces a signal phase shift of:
\begin{equation}
\Delta \phi_{\text{sig}} = -k_{\text{eff}} a T^2 \left(1 + 2\beta - 2\alpha\beta + \beta^2\right)
\end{equation}

\subsection*{Topological Feasibility and Real-Estate Constraints}
The existence of simultaneous roots for $\alpha$ and $\beta$ that satisfy these cancellation conditions is guaranteed topologically. In the far-field limit where the atomic wavepacket's travel distance is vanishingly small compared to the distance to the gravitational source ($v_r T \ll x_0$), the potential reduces to the standard quadratic gravity gradient seen in terrestrial experiments. It is well-established that multi-loop sequences inherently exist that perfectly close and cancel initial kinematics in such polynomial potentials. Because the exact $1/x$ satellite potential is a smooth, continuous deformation of this quadratic approximation, the roots for $\alpha$ and $\beta$ must trace continuous non-vanishing paths in the parameter space. Thus, exact cancellation points remain topologically protected in the near-field $1/x$ regime.

Exact symbolic integrations and numerical root-finding algorithms evaluating the exact satellite potential confirm these topological intersections. Crucially, this exact calculation is necessary because it demonstrates that the specific physical roots (e.g., $\alpha \approx 4.6$ and $\beta \approx 10.6$ for $x_0\approx 1$ m and $T \approx 65$ s) required to achieve dual-cancellation do not force the atoms to unreasonable distances. The resulting atomic travel distance extends to approximately 10 meters, proving that the cancellation scheme is physically viable and geometrically compatible with the real-estate constraints of the $\sim 10$ meter satellite shadow boom.
\end{appendices}

\bibliographystyle{plain}
\bibliography{refs}

@article{LIGOScientific:2016aoc,
    author = "Abbott, B. P. and others",
    collaboration = "LIGO Scientific, Virgo",
    title = "{Observation of Gravitational Waves from a Binary Black Hole Merger}",
    eprint = "1602.03837",
    archivePrefix = "arXiv",
    primaryClass = "gr-qc",
    reportNumber = "LIGO-P150914",
    doi = "10.1103/PhysRevLett.116.061102",
    journal = "Phys. Rev. Lett.",
    volume = "116",
    number = "6",
    pages = "061102",
    year = "2016"
}

@article{LISA:2017pwj,
    author = "Amaro-Seoane, Pau and others",
    collaboration = "LISA",
    title = "{Laser Interferometer Space Antenna}",
    eprint = "1702.00786",
    archivePrefix = "arXiv",
    primaryClass = "astro-ph.IM",
    month = "2",
    year = "2017"
}

@article{MAGIS-100:2021etm,
    author = "Abe, Mahiro and others",
    collaboration = "MAGIS-100",
    title = "{Matter-wave Atomic Gradiometer Interferometric Sensor (MAGIS-100)}",
    eprint = "2104.02835",
    archivePrefix = "arXiv",
    primaryClass = "physics.atom-ph",
    reportNumber = "FERMILAB-PUB-21-031-AD-DI-FESS-QIS-T",
    doi = "10.1088/2058-9565/abf719",
    journal = "Quantum Sci. Technol.",
    volume = "6",
    number = "4",
    pages = "044003",
    year = "2021"
}

@article{NANOGrav:2023hvm,
    author = "Afzal, Adeela and others",
    collaboration = "NANOGrav",
    title = "{The NANOGrav 15 yr Data Set: Search for Signals from New Physics}",
    eprint = "2306.16219",
    archivePrefix = "arXiv",
    primaryClass = "astro-ph.HE",
    reportNumber = "FERMILAB-PUB-23-589-T",
    doi = "10.3847/2041-8213/acdc91",
    journal = "Astrophys. J. Lett.",
    volume = "951",
    number = "1",
    pages = "L11",
    year = "2023",
    note = "[Erratum: Astrophys.J.Lett. 971, L27 (2024), Erratum: Astrophys.J. 971, L27 (2024)]"
}

@article{Sesana:2019vho,
    author = "Sesana, Alberto and others",
    title = "{Unveiling the gravitational universe at $\mu$-Hz frequencies}",
    eprint = "1908.11391",
    archivePrefix = "arXiv",
    primaryClass = "astro-ph.IM",
    doi = "10.1007/s10686-021-09709-9",
    journal = "Exper. Astron.",
    volume = "51",
    number = "3",
    pages = "1333--1383",
    year = "2021"
}

@article{Fedderke:2020yfy,
    author = "Fedderke, Michael A. and Graham, Peter W. and Rajendran, Surjeet",
    title = "{Gravity Gradient Noise from Asteroids}",
    eprint = "2011.13833",
    archivePrefix = "arXiv",
    primaryClass = "gr-qc",
    doi = "10.1103/PhysRevD.103.103017",
    journal = "Phys. Rev. D",
    volume = "103",
    number = "10",
    pages = "103017",
    year = "2021"
}

@article{Fedderke:2022kxq,
    author = "Fedderke, Michael A. and Graham, Peter W. and Macintosh, Bruce and Rajendran, Surjeet",
    title = "{Astrometric gravitational-wave detection via stellar interferometry}",
    eprint = "2204.07677",
    archivePrefix = "arXiv",
    primaryClass = "astro-ph.IM",
    reportNumber = "FERMILAB-PUB-22-979-SQMS-V",
    doi = "10.1103/PhysRevD.106.023002",
    journal = "Phys. Rev. D",
    volume = "106",
    number = "2",
    pages = "023002",
    year = "2022"
}

@article{Dimopoulos:2008sv,
    author = "Dimopoulos, Savas and Graham, Peter W. and Hogan, Jason M. and Kasevich, Mark A. and Rajendran, Surjeet",
    title = "{An Atomic Gravitational Wave Interferometric Sensor (AGIS)}",
    eprint = "0806.2125",
    archivePrefix = "arXiv",
    primaryClass = "gr-qc",
    reportNumber = "SLAC-PUB-13336",
    doi = "10.1103/PhysRevD.78.122002",
    journal = "Phys. Rev. D",
    volume = "78",
    pages = "122002",
    year = "2008"
}

@article{China10pK,
    author = "Xiong, Wei and others",
    title = "{Quantum gases below 10 pK in Space}",
    doi = "10.1126/science.aea5324",
    journal = "Science",
    year = "2026"
}

@article{Fixler:2007is,
    author = "Fixler, J. B. and Foster, G. T. and McGuirk, J. M. and Kasevich, M. A.",
    title = "{Atom interferometer measurement of the Newtonian constant of gravity}",
    doi = "10.1126/science.1135459",
    journal = "Science",
    volume = "315",
    pages = "74--77",
    year = "2007"
}

@article{Dubetsky:2016nhg,
    author = "Dubetsky, B. and Libby, S. B. and Berman, P. R.",
    title = "{Atom interferometry in the presence of an external test mass}",
    eprint = "1601.00355",
    archivePrefix = "arXiv",
    primaryClass = "physics.atom-ph",
    doi = "10.3390/atoms4020014",
    journal = "Atoms",
    volume = "4",
    number = "2",
    pages = "14--42",
    year = "2016"
}

@article{Hogan:2015xla,
    author = "Hogan, Jason M. and Kasevich, Mark A.",
    title = "{Atom interferometric gravitational wave detection using heterodyne laser links}",
    eprint = "1501.06797",
    archivePrefix = "arXiv",
    primaryClass = "physics.atom-ph",
    doi = "10.1103/PhysRevA.94.033632",
    journal = "Phys. Rev. A",
    volume = "94",
    number = "3",
    pages = "033632",
    year = "2016"
}

@article{Kovachy:2015ygf,
    author = "Kovachy, Tim and Hogan, Jason M. and Sugarbaker, Alex and Dickerson, Susannah M. and Donnelly, Christine A. and Overstreet, Chris and Kasevich, Mark A.",
    title = "{Matter Wave Lensing to Picokelvin Temperatures}",
    doi = "10.1103/PhysRevLett.114.143004",
    journal = "Phys. Rev. Lett.",
    volume = "114",
    number = "14",
    pages = "143004",
    year = "2015"
}

@article{Everitt:2015qri,
    author = "Everitt, C. W. F. and others",
    title = "{The Gravity Probe B test of general relativity}",
    doi = "10.1088/0264-9381/32/22/224001",
    journal = "Class. Quant. Grav.",
    volume = "32",
    number = "22",
    pages = "224001",
    year = "2015"
}

@article{MAIUS,
author = "Becker, D. and others",
	date = {2018/10/01},
	doi = {10.1038/s41586-018-0605-1},
	id = {Becker2018},
	isbn = {1476-4687},
	journal = {Nature},
	number = {7727},
	pages = {391--395},
	title = {Space-borne Bose--Einstein condensation for precision interferometry},
	url = {https://doi.org/10.1038/s41586-018-0605-1},
	volume = {562},
	year = {2018}}

@article{Gardner_2023,
   title={The James Webb Space Telescope Mission},
   volume={135},
   ISSN={1538-3873},
   url={http://dx.doi.org/10.1088/1538-3873/acd1b5},
   DOI={10.1088/1538-3873/acd1b5},
   number={1048},
   journal={Publications of the Astronomical Society of the Pacific},
   publisher={IOP Publishing},
   author={Gardner, Jonathan P. and others},
   year={2023},
   month="June", pages={068001} }

@article{DSX,
    author = {Johnston, W. R. and others},
    title = {Overview of the Demonstration and Science Experiments (DSX) Mission},
    journal = {Journal of Geophysical Research: Space Physics},
    volume = {128},
    number = {4},
    pages = {e2022JA030771},
    doi = {https://doi.org/10.1029/2022JA030771},
    url = {https://agupubs.onlinelibrary.wiley.com/doi/abs/10.1029/2022JA030771},
    eprint = {https://agupubs.onlinelibrary.wiley.com/doi/pdf/10.1029/2022JA030771},
    note = {e2022JA030771 2022JA030771},
    year = {2023}
}

@article{Tissino:2026skt,
    author = "Tissino, Jacopo and others",
    title = "{The geometry of lunar gravitational wave detection}",
    eprint = "2606.04918",
    archivePrefix = "arXiv",
    primaryClass = "gr-qc",
    month = "6",
    year = "2026"
}

@article{Kawamura:2023flo,
    author = "Kawamura, Seiji",
    collaboration = "DECIGO working group",
    title = "{Space gravitational wave antenna DECIGO and B-DECIGO}",
    doi = "10.22323/1.444.1516",
    journal = "PoS",
    volume = "ICRC2023",
    pages = "1516",
    year = "2023"
}

@article{Ebadi:2026cyw,
    author = "Ebadi, Reza and Rajendran, Surjeet",
    title = "{Low Frequency Gravitational Wave Detection with Gravito-Magnetism}",
    eprint = "2609.35962",
    archivePrefix = "arXiv",
    primaryClass = "gr-qc",
    reportNumber = "FERMILAB-PUB-26-0722-SQMS-V",
    month = "9",
    year = "2026"
}

@article{Fedderke:2021kuy,
    author = "Fedderke, Michael A. and Graham, Peter W. and Rajendran, Surjeet",
    title = "{Asteroids for {\ensuremath{\mu}}Hz gravitational-wave detection}",
    eprint = "2112.11431",
    archivePrefix = "arXiv",
    primaryClass = "gr-qc",
    reportNumber = "FERMILAB-PUB-21-865-SQMS-V",
    doi = "10.1103/PhysRevD.105.103018",
    journal = "Phys. Rev. D",
    volume = "105",
    number = "10",
    pages = "103018",
    year = "2022"
}

@article{GAIA,
   title={The Gaia Mission},
   volume={595},
   ISSN={1432-0746},
   url={http://dx.doi.org/10.1051/0004-6361/201629272},
   DOI={10.1051/0004-6361/201629272},
   journal={Astronomy and Astrophysics},
   publisher={EDP Sciences},
   author={ Prusti, T. and others},
   year={2016},
   month=Nov, pages={A1} }

@article{Marshall:2025ahl,
    author = "Marshall, Mason C. and others",
    title = "{High-Stability Single-Ion Clock with 5.5{\texttimes}10-19 Systematic Uncertainty}",
    eprint = "2504.13071",
    archivePrefix = "arXiv",
    primaryClass = "physics.atom-ph",
    doi = "10.1103/hb3c-dk28",
    journal = "Phys. Rev. Lett.",
    volume = "135",
    number = "3",
    pages = "033201",
    year = "2025"
}

@article{dolde2025direct,
  title={Direct measurement of the P 0 3 clock state natural lifetime in Sr 87},
  author={Dolde, Jonathan and Ganapathy, Dhruva and Zheng, Xin and Ma, Shuo and Beloy, Kyle and Kolkowitz, Shimon},
  journal={Physical Review A},
  volume={112},
  number={2},
  pages={023121},
  year={2025},
  publisher={APS}
}

@article{Carman:2024nee,
    author = "Carman, Samuel P. and Rudolph, Jan and Garber, Benjamin E. and Van de Graaff, Michael J. and Swan, Hunter and Jiang, Yijun and Nantel, Megan and Abe, Mahiro and Barcklay, Rachel L. and Hogan, Jason M.",
    title = "{Collinear Three-Photon Excitation of a Strongly Forbidden Optical Clock Transition}",
    eprint = "2406.07902",
    archivePrefix = "arXiv",
    primaryClass = "physics.atom-ph",
    reportNumber = "FERMILAB-PUB-24-0307-V",
    doi = "10.1103/qk3v-46y8",
    journal = "Phys. Rev. X",
    volume = "15",
    number = "3",
    pages = "031051",
    year = "2025"
}

@article{kim2025atomic,
  title={Atomic coherence of 2 minutes and instability of 1.5$\times$ 10-18 at 1 s in a Wannier-Stark lattice clock},
  author={Kim, Kyungtae and Aeppli, Alexander and Warfield, William and Chu, Anjun and Rey, Ana Maria and Ye, Jun},
  journal={Physical Review Letters},
  volume={135},
  number={10},
  pages={103601},
  year={2025},
  publisher={APS}
}

@article{Roura:2015xsa,
    author = "Roura, Albert",
    title = "{Circumventing Heisenberg's uncertainty principle in atom interferometry tests of the equivalence principle}",
    eprint = "1509.08098",
    archivePrefix = "arXiv",
    primaryClass = "physics.atom-ph",
    doi = "10.1103/PhysRevLett.118.160401",
    journal = "Phys. Rev. Lett.",
    volume = "118",
    number = "16",
    pages = "160401",
    year = "2017"
}

@article{Overstreet:2017gdp,
    author = "Overstreet, Chris and Asenbaum, Peter and Kovachy, Tim and Notermans, Remy and Hogan, Jason M. and Kasevich, Mark A.",
    title = "{Effective inertial frame in an atom interferometric test of the equivalence principle}",
    eprint = "1711.09986",
    archivePrefix = "arXiv",
    primaryClass = "physics.atom-ph",
    doi = "10.1103/PhysRevLett.120.183604",
    journal = "Phys. Rev. Lett.",
    volume = "120",
    number = "18",
    pages = "183604",
    year = "2018"
}

@article{Asenbaum:2020era,
    author = "Asenbaum, Peter and Overstreet, Chris and Kim, Minjeong and Curti, Joseph and Kasevich, Mark A.",
    title = "{Atom-Interferometric Test of the Equivalence Principle at the $10^{-12}$ Level}",
    eprint = "2005.11624",
    archivePrefix = "arXiv",
    primaryClass = "physics.atom-ph",
    doi = "10.1103/PhysRevLett.125.191101",
    journal = "Phys. Rev. Lett.",
    volume = "125",
    number = "19",
    pages = "191101",
    year = "2020"
}

@article{LISAPathfinder:2018sdh,
    author = "Armano, M and others",
    collaboration = "LISA Pathfinder",
    title = "{LISA Pathfinder Platform Stability and Drag-free Performance}",
    eprint = "1812.05491",
    archivePrefix = "arXiv",
    primaryClass = "astro-ph.IM",
    doi = "10.1103/PhysRevD.99.082001",
    journal = "Phys. Rev. D",
    volume = "99",
    number = "8",
    pages = "082001",
    year = "2019"
}

\end{document}